\documentclass{IEEEcsmag}

\usepackage[colorlinks,urlcolor=blue,linkcolor=blue,citecolor=blue]{hyperref}
\expandafter\def\expandafter\UrlBreaks\expandafter{\UrlBreaks\do\/\do\*\do\-\do\~\do\'\do\"\do\-}
\usepackage{upmath,color,tabularx}
\usepackage{float}

\jvol{XX}
\jnum{XX}
\paper{8}
\jmonth{Month}
\jname{Publication Name}
\jtitle{Publication Title}
\pubyear{2021}

\begin{document}

\sptitle{Special Issue on Critical Data Visualization}

\title{The UDV Card Deck: A Collaborative Design Framework to Facilitate Urban Visualization Conversations}

\author{Damla Çay}
\affil{Moholy-Nagy University of Art and Design, Budapest, Hungary}

\author{Till Nagel}
\affil{Technische Hochschule Mannheim, Mannheim, Germany}

\author{Sebastian Meier}
\affil{Potsdam University of Applied Sciences, Potsdam, Germany}

\markboth{THEME/FEATURE/DEPARTMENT}{THEME/FEATURE/DEPARTMENT}

\begin{abstract}\looseness-1
This paper presents the Urban Data Visualization~(UDV) card deck, a tool designed to facilitate reflective discussions and inform the collaborative design process of urban data visualizations. The UDV card deck was developed to bridge the gap between theoretical knowledge and practice in workshop settings, fostering inclusive and reflective approaches to visualization design. Drawing from urban visualization design literature and the results from a series of expert workshops, these cards summarize key considerations when designing urban data visualizations. The card deck guides different activities in an engaging, collaborative, and structured format, promoting inclusion of diverse urban actors. We introduce the card deck and its goals, demonstrate its use in four case studies, and discuss our findings. Feedback from workshop participants indicates that the UDV card deck can serve as a supportive and reflective tool for urban data visualization researchers, designers and practitioners.
\end{abstract}

\maketitle

\chapteri{T}he development of effective and compelling urban data visualizations is a complex task that necessitates input from multidisciplinary stakeholders \cite{mcmillan2016data}. Balancing diverse needs, constraints, and opportunities requires the understanding of a rich set of considerations. However, integrating these considerations into the design process in a collaborative setting can often be challenging \cite{simonsen2008participative}. To navigate this complexity and foster effective collaboration among stakeholders, we introduce the Urban Data Visualization (UDV) card deck, a design tool specifically crafted to facilitate the collaborative \textit{ideation} and critical \textit{reflection} of urban data visualization designs.

The UDV card deck consists of three types of cards each serving a unique function in the design process. It is based on the taxonomy of an urban visualization design space \cite{Goodwin_2021}, which provides the critical considerations and dimensions that need to be addressed during the visualization process. The work presented in this paper makes this design space accessible and actionable, by creating a card deck that allows stakeholders to visually explore, engage, and deliberate on a wide array of considerations in a playful, interactive manner.

In this paper, we discuss the design rationale behind the UDV card deck, developed through an iterative, user-centered approach that draws on existing design principles and critical perspectives in urban data visualization.
By supporting the transfer between theory and practice, and bridging the gap between abstract concepts and tangible design elements, it aims to be a platform for collaborative exploration.
Building on these foundations, we make three key contributions: (1) we introduce a new card-based design artifact that operationalizes theoretical considerations specific to urban data visualization; (2) we detail an iterative design process, refined through four case studies involving diverse stakeholders; and (3) we demonstrate how the card deck fosters collaborative, inclusive, and reflective design practices through two example activities. We further reflect on participant feedback, outline broader implications for the card deck’s usage, and propose future directions for advancing reflective and inclusive practices in urban data visualization.

\begin{figure*}[hbt!]
  \centering
  \includegraphics[width=\textwidth]{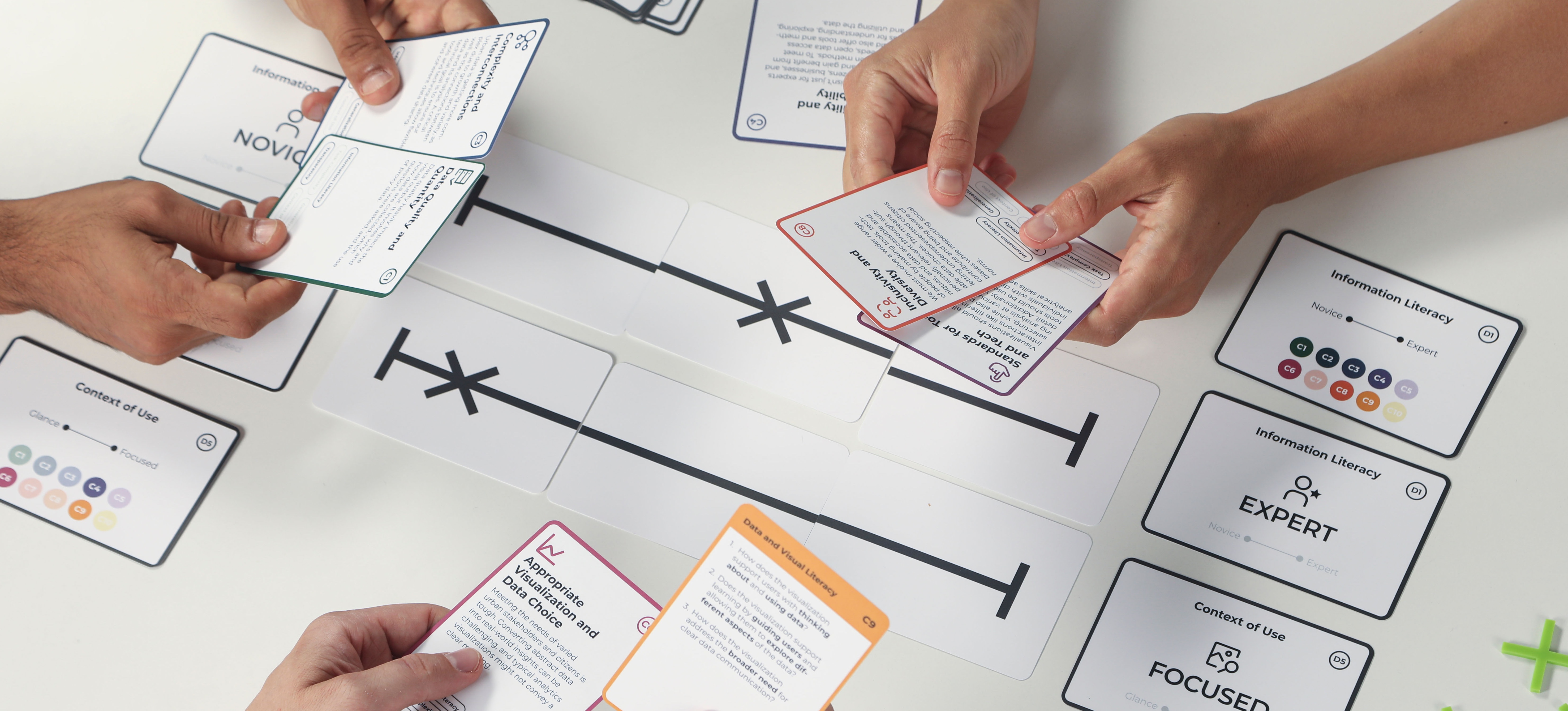}
  \vspace*{-5mm}
  \caption{UDV Cards in use. On the table, two dimension cards -- Information Literacy (novice to expert) and Context of Use (glance to focused) -- are visible, along their respective axes. The discussion centers on an urban visualization, which the participants have identified as designed for users with mid-level literacy and intended for a glance-based rather than a focused view. Holding consideration cards, they actively deliberate on design implications.}
  \label{fig:udvcardsinuse}
\end{figure*}

\section{BACKGROUND}
\label{sec:background}

In the evolving field of data visualization, urban data visualization presents a set of challenges and opportunities \cite{Goodwin_2021}. Deriving, collecting, analyzing, and visualizing urban data becomes increasingly significant, a similar rise can be observed across various data visualization domains dealing with highly heterogeneous data. 
Unlike general-purpose visualization frameworks, urban contexts introduce additional spatial, infrastructural, and social considerations that shape how data is collected, represented, and interpreted. These factors add complexity to visualization design, particularly when addressing public engagement, policymaking, and built environments. Moreover, urban data visualization involves a broad and diverse spectrum of stakeholders throughout the visualization construction process \cite{VandeMoere2012}. This diversity of perspectives spans from privacy concerns of citizens, to public administrations and businesses setting up and maintaining data processes and infrastructures, to visualization system users, which range from data visualization experts, urban planners, decision-makers, to citizens themselves \cite{gooch2018amplifying}. Such a heterogeneous group brings a wealth of diverging needs.
Tailoring design approaches for creating urban data visualizations can help address these particular requirements. These approaches aim to assist researchers and practitioners in incorporating the varied perspectives throughout the different stages of the design process, thereby facilitating more inclusive and effective urban data visualization strategies. 

The focus on people as the makers, users and subjects of urban data visualizations was a result of the workshop series that formed the groundwork (see \cite{Goodwin_2021}) for the UDV card deck. By acknowledging the potential effects such data and their visualizations can have (compare the cards' considerations like trust, accessibility or inclusivity), we see in the UDV card deck the chance to empower people to critically reflect and better understand urban data visualizations and for the involved visualization designers support what Senger et al. framed as \textit{Reflective Design} \cite{sengers2005reflective} through participatory design. From this perspective, the UDV card deck can be positioned as a practical tool of knowledge transfer in the larger body of critical perspectives particularly on information visualization \cite{dork2013critical,dignazio2023data} and cartography  \cite{crampton2005introduction}. Within the larger discourse of the power of data and the technologies surrounding its acquisition and use, some research focuses specifically on urban peculiarities, like Mattern's critical reflection on urban dashboards \cite{mattern2021}.

Most works only theoretically reflect upon challenges and opportunities, at best provide design directions to researchers and practitioners, but rarely diversify or empower perspectives  in the design process. The UDV card deck tries to close this gap and help diverse stakeholders jointly reflect, discuss and design urban data visualizations.

A major approach to encourage the active participation and collective input of diverse stakeholders are co-design workshops \cite{kerzner2018framework}. Workshops serve as critical platforms for inclusive design processes, and benefit from methodologies and tools that promote clarity and structure, and facilitate dialogue among participants \cite{kerzner2018framework}. Low-fidelity tools, such as worksheets and cards, have demonstrated helpful in supporting effective collaboration among participants from a wide range of backgrounds, for instance in workshops for teaching data visualization \cite{roberts2022reflections}. Worksheets offer a guided methodology through providing structured templates, mitigating confusion and maintaining a clear trajectory during a workshop \cite{Roberts_2015}. Design cards provide activity prompts or bite-sized theoretical knowledge, fostering dynamic and informed discussions \cite{lomas2021design}. Such physical cards have gained considerable popularity as design tools, largely due to their simplicity, tangibility, and ease of manipulation (cf. \cite{roy2019cards, aarts2020design, wolfel2013method}).

There are many existing design tools that explore the utility of cards or sheets within context of data visualization \cite{Roberts_2015, wang2020cheat}. Numerous card sets are available that summarize the characteristics of different chart types. Typically, each includes the chart's name, a description, a visual example, usage scenarios, and its suitable dataset type. VizItCards offers a structured approach to aid in various stages of visualization design \cite{he2016v}. He and Adar align VizItCards with existing methodologies \cite{mckenna2014designactivity}, which explicitly connects the design process to visualization design decisions. This framework outlines four activities (understand, ideate, make, and deploy) aligning with outcomes from Munzner’s nested model \cite{munzner2009nested}. Wang et al. \cite{wang2020cheat} present the concept of cheat sheets for data visualization techniques, offering concise graphical explanations and textual annotations to cater to a broad audience's need for accessible material, facilitating understanding, application, and awareness of data visualization principles and pitfalls. 

The development of the UDV card deck addresses a specific gap in existing high-level visualization design tools. While current card sets and sheets offer support in generic visualization steps and provide a broad overview of potential design options, there is an additional need to include domain-specific considerations in the design process. More recent examples such as the VisFutures \cite{dalton2023} cards explore different use cases such as visualization focused futuring activities. It aims to foster inclusive discussions among a diverse group of actors, concerning critical data issues that could impact the future of data, visualization, and technology. The UDV card deck aims not to replace these existing tools but to complement them by providing targeted support for navigating the complexities inherent in urban visualization. Unlike broader visualization design tools, the UDV Cards serve as reminders, ensuring that design decisions consistently address crucial elements of urban visualization throughout every stage of the design process. This focused and tailored approach distinguishes the UDV Cards, offering a targeted and critical tool for urban visualization designers.

We discuss our work in the context of three reviews on design card sets. Roy and Warren highlighted the history of card decks as design tools and surveyed 155 card-based tools, encompassing design methods, human-centered design, and domain-specific designs \cite{roy2019cards}. A systematic literature survey by Aarts et al investigating the use of design cards \cite{aarts2020design} emphasized the significance of carefully designing the communication features of the cards. Their card sorting study revealed that users prefer aesthetic, well designed cards that lean more towards abstract and evocative representations rather than explicitly operational ones. Our card set is designed with this preference in mind, aiming to strike the right balance between abstraction and clarity. Wölfel and Merrit introduced categorizations for design cards that include purpose, duration of use, system of use, customization, and formal qualities \cite{wolfel2013method}. Our card deck is context-specific (urban data visualization), aims to be applicable at different points in the design process (ideation, reflection), and comes with specific usage instructions. While our set does not fit perfectly into the customization category, it provides novel dimensions that afford user interactions such as flipping a card or placing tokens along an axis. The design of these interactions and the cards themselves is the outcome of an iterative user-centric design process, which we will outline in the next section.

\begin{figure*}[h!]
  \centering
  \includegraphics[width=\textwidth]{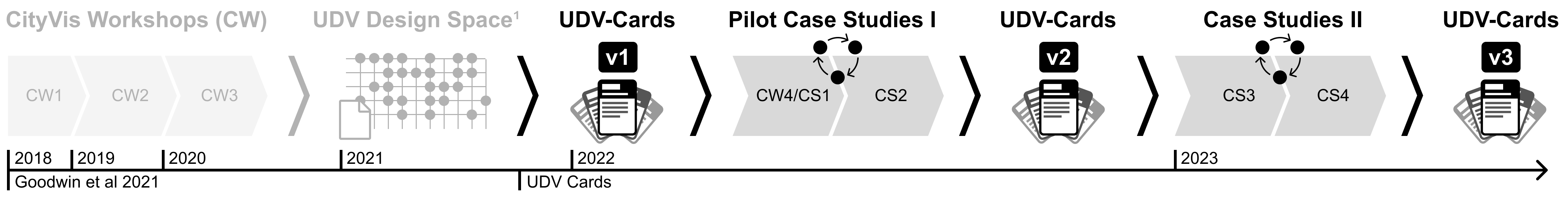}
  \vspace*{-5mm}
  \caption{Timeline of the development of the UDV card deck. From the initial workshops resulting in the considerations and dimensions, to the iterative design and evaluation of the cards through case studies, resulting in the current version.}
  \label{fig:udvtimeline}
\end{figure*}

\section{GENESIS \& APPROACH}\label{sec:genesis}

The card tool presented in this paper is the result of an ongoing knowledge exchange of urban data visualisation researchers, designers and practitioners facilitated through the CityVis platform, particularly through the academic CityVis Workshops, held at IEEEVIS in 2018 and 2019 and the ACM e-Energy conference in 2020. Over the years, the CityVis workshop series incorporated the needs, experiences, challenges, and lessons learnt from the involved stakeholders. The series had different topics and foci, ensuring the rich pool of outcomes were based on the contributions of a diverse urban data visualization community. Summarizing the three workshops (CW1-3, see Fig.~\ref{fig:udvtimeline}), a comprehensive set of essential considerations for incorporating human perspectives into the urban visualization design space was developed \cite{Goodwin_2021}. These considerations and design dimensions serve as the foundation of our card deck and are vital in facilitating meaningful discussions during workshops. We refer to UDV Repository\footnote{\url{https://github.com/damlacay/udv}} for a detailed account of these considerations and dimensions within the card deck.

The design of the cards and the activities presented in this paper represent the third iteration of the UDV card deck, designed in an iterative, user-centric process. Drawing on  urban data visualization design space, we transformed key aspects into a set of cards and supporting activities, inspired by existing design card systems. These cards where then prototyped in both physical and digital formats and initially evaluated in pilot case studies (CS1, CS2, see Fig.~\ref{fig:udvtimeline}). During these initial case studies, participants acknowledged the potential and usefulness of the UDV cards but also reported a steep learning challenge, characterizing the content as "overwhelming" and "complicated," particularly at the beginning of a session. 
We refer to these workshops as case studies -- real-world settings for testing the deck -- while activities describe how participants engange with the deck. Feedback from these early sessions guided further refinements of both the cards and activities, which were tested in two subsequent case studies. Before detailing all case studies that informed our design, we  introduce the third and most recent iteration of the UDV card deck.

\begin{figure*}[hbt!]
  \centering
  \includegraphics[width=\textwidth]{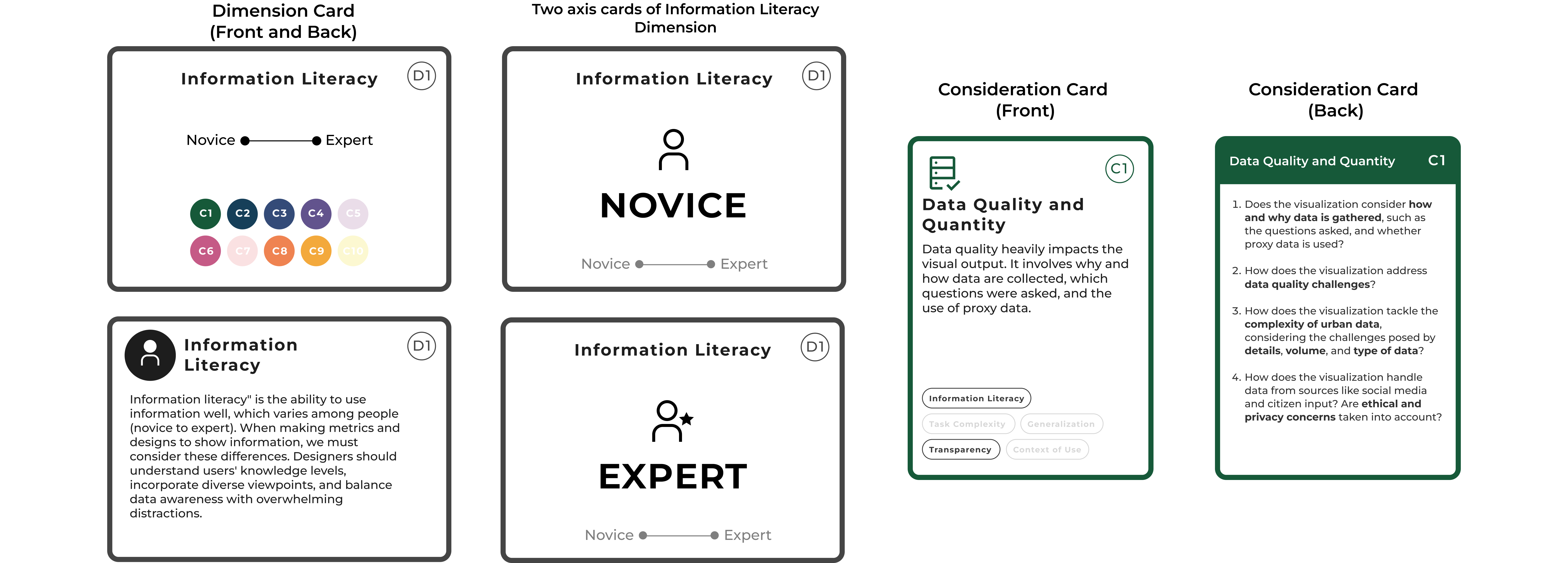}
  \vspace*{-5mm}
  \caption{A set of UDV cards with dimensions cards on the left, and consideration cards on the right. As an example, the dimension card "Information Literacy" is shown with its front side showing related considerations by colored circles at the bottom, and its back side introducing the dimension. Below, the two associated dimension axis cards are shown with both lower and upper ends of the axis (here: Novice and Expert). On the right, a selected consideration card is shown (here: Data Quality and Quantity), with the front displaying a brief explanation, and its related dimensions through the tags at the bottom. The back side of this card consists of a set of questions to consider. The highlighted color circle C1 on the dimension card's front, and the highlighted tag "Information Literacy" on the consideration card's front indicate the bidirectional links between.}
  \label{fig:udvcards}
\end{figure*}

\section{THE UDV CARD DECK}\label{sec:deck}

The Urban Data Visualization card deck provides a physical means to explore, discuss, and employ relevant topics related to urban data visualization workshop settings. Designed to make relevant considerations accessible, the cards offer a tangible approach to engage with theoretical knowledge, while allowing for easy manipulation, direct collaboration, and quicker retention of information. The UDV card deck is designed to assist multidisciplinary stakeholders in ideating and discussing urban data visualization designs while it can also be used by researchers and educators. The identified \textbf{considerations} span a broad spectrum, namely Data Quality and Quantity, Physical Context and Infrastructure, Complexity and Interconnections, Availability and Accessibility, Standards for Tools and Tech, Appropriate Visualization and Data Choice, Outreach and Engagement, Inclusivity and Diversity, Data and Visual Literacy, and Citizen Trust. Complementing these considerations, the design \textbf{dimensions} are Information Literacy, Task Complexity, Generalization, Transparency, and Context of Use. The primary goal of the cards is to position an urban data visualization project within selected dimensions, discuss considerations and reflect on their interrelations. The focus can be on either an existing project, or a future one. This process prompts critical reflection on how design considerations interact in visualization design.

The UDV card deck comprises three types of cards: considerations, dimensions, and dimension axes cards (Fig.~\ref{fig:udvcards}). The card deck consists of 10 consideration cards, 5 dimension cards, and 2 axis cards for each dimension (plus 9 axis line cards) resulting in 34 cards in total. Addressing complexity identified in pilot studies, our design strategy was two-fold: maintain a visually uncomplicated presentation while keeping consideration and dimension cards visually distinct, and ensure overall textual clarity. Cards incorporate both text and icons, aligning with popular design card sets' features \cite{aarts2020design}. The textual content was translated from academic jargon to a more accessible language, preserving the essence of the original material.

\textbf{Consideration Cards:} Each consideration card displays its title, as defined in Goodwin et al.'s work \cite{Goodwin_2021}, alongside a relevant icon, and an ID. Below, the front shows a descriptive text, and related dimensions as highlighted tags. The back side features a set of questions with emphasized key terms to facilitate discussion among participants (see Fig.~\ref{fig:udvcards}). These questions are numbered to aid in cross-referencing and documentation. We employed a pronounced hue-based color-coding scheme to enhance differentiation between cards.

\textbf{Dimension Cards:} Dimension cards exhibit a name, an ID, an axis preview, and related considerations on the front side. The colored consideration circles are highlighted for participants to easily select the relevant consideration cards. On the back of each dimension card, an explanatory text is shown (see Fig.~\ref{fig:udvcards}). The cards adopt a horizontal layout with distinct visual icons, making them easily distinguishable from consideration cards. 

\textbf{Dimension Axis Cards:} Dimension Axes Cards visually and textually represent the two extremes of a dimension's axis (see Fig.~\ref{fig:udvcards}). They also display the dimension's title to facilitate mapping and understanding. Additionally, the card deck features three sets of blank visual axes, with each set comprising three cards that show the beginning, the connection, and the end of the axis. These cards can be flipped to display an 'X' that marks either the current state of the visualization being critiqued or the targeted position for a future or refined visualization.

The physical cards are printed on thick, 300-gsm paper, measuring $8\times 12$ cm$^{2}$, and housed in a cardboard box. A folded instruction sheet, which concisely outlines activities, accompanies the deck. All supplemental resources -- including a print-ready version of the full card set, a digital version for remote and hybrid workshops, and the detailed instructions -- are accessible at \url{https://cards.cityvis.io}.

\begin{table*}[hbt!]
    \centering
    \begin{tabular}{|c|p{6cm}|p{6cm}|}
    \hline
    \textbf{Stage} & \textbf{Reflection Activity} & \textbf{Ideation Activity} \\ \hline
    Purpose & To systematically analyze and critique existing urban data visualizations. & This activity involves using the UDV card deck to brainstorm concepts for a new data visualization. \\ \hline
    Introduction & \multicolumn{2}{|p{12cm}|}{The activity begins with an introduction to the UDV card deck, explaining each type of card and its role in the activity. If there are more than 5 participants, they are divided into small groups. The cards are provided to the participants, either physically or virtually.} \\ \hline
    Tasks for Facilitator & \multicolumn{2}{|p{12cm}|}{Facilitators document the work by taking in-progress pictures of the activity, and the outcomes (e.g., filming the presentation, or taking pictures of the resulting artifacts).} \\ \hline
    Tasks/Rules & Participants are provided with an existing urban data visualization. They critique and discuss the strengths and weaknesses of the visualization according to different aspects, such as data quality, visual encoding, or physical context. & Participants are provided with an urban data visualisation challenge, for which they develop ideas. Ideally participants are provided with context information and requirements from domain-experts. \\ \hline
    Core Activity & Participants carry out the critical reflection, using the UDV card deck as a guide. Optionally, participants are encouraged to propose potential improvements or alternatives based on their card analysis. & Participants carry out the ideation, using the UDV card deck as a guide. They are encouraged to consider different aspects of their design choices, and to collaborate and communicate with other stakeholders. \\ \hline
   
    Outcomes & Participants present their critique to the larger group, explaining their thoughts and proposed improvements. & Participants present their design idea, explaining their thought process and the rationale behind their choices. \\ \hline
    Discussion & After each presentation, a discussion ensues, allowing for deeper exploration of each critique and facilitating shared learning. & After each presentation, a discussion ensues, allowing for deeper exploration of each design idea. \\ \hline
    \end{tabular}
    \vspace*{1mm}
    \caption{Step-by-step procedure of activities Reflection and Ideation using UDV cards.}
    \label{tab:procedure}
\end{table*}

\subsection{Design Iterations}

In the first version (V1, see Fig.~\ref{fig:udvtimeline}), both dimensions and consideration cards used a square format and relied on categorical color coding to differentiate the two types. However, seven participants from CS1 found it complicated and overwhelming, noting difficulty in quickly identifying the card types. Additionally, feedback from CS1 and CS2 underscored the need for additional instructional materials, as participants often asked facilitators clarifying questions during the activities. Building on these insights, the next iteration replaced the card shape with a rectangular, playing-card format, arranging consideration cards vertically and dimension cards horizontally. Color coding was then reserved exclusively for the consideration cards, while dimension cards adopted a black-and-white design. By visually separating the two card types more distinctly, participants in the subsequent workshops were able to more quickly grasp each card's function and reduce the time spent matching dimensions to considerations. Several CS3 and CS4 participants found the revised cards to be intuitive and straightforward, a sentiment reflected in post-workshop questionnaires: nearly three-quarters of participants indicated that the intent of the cards was clear, and slightly more than that found them consistent (see Feedback for details). This aligned with fewer interruptions to clarify card usage during group work.
Finally, version 3 integrated supplemental materials, such as instructional sheets and facilitator slides, to address the onboarding challenges that earlier participants had identified. These materials offer step-by-step guidance for different activities, and suggest ways to explore and select the cards effectively. 

\subsection{Activities with the UDV card deck}

We conducted two types of workshop activities the UDV card deck: design reflection and design ideation (see Table \ref{tab:procedure}). In a design reflection activity, participants use the cards to critically reflect on existing urban data visualizations, discussing strengths and weaknesses according to various aspects such as data quality, visual encoding, or physical context. Participants are encouraged to propose potential improvements or alternatives to the analyzed visualisation. In the design ideation activity, participants use the card deck to brainstorm concepts for a new data visualization. Both activities aim to foster creativity, encourage in-depth discussion of design choices, and facilitate collaboration among stakeholders from different backgrounds. 

All activities were facilitated by the authors of this paper, who played a crucial role in guiding participants, maintaining focus, and ensuring alignment with the workshop aims. Effective facilitation, as Kerzner et al. \cite{kerzner2018framework} suggest, can enhance collegiality and trust among participants by creating an environment where ideas are valued and understood. To support this, facilitators used introductory slides and activity sheets, refining them iteratively based on experience to better aid future facilitators. These materials are available in the UDV Repository.

\section{CASE STUDIES AND EVALUATION}

\begin{table*}[ht]
    \centering
    %\begin{tabularx}{\textwidth}{|l|l|>{\raggedright\arraybackslash}X|>{\raggedright\arraybackslash}X|>{\raggedright\arraybackslash}X|l|>{\raggedright\arraybackslash}X|}
    \begin{tabularx}{\textwidth}{|l|l|>{\raggedright\arraybackslash}p{0.1\hsize}|>{\raggedright\arraybackslash}p{0.15\hsize}|>{\raggedright\arraybackslash}p{0.2\hsize}|l|>{\raggedright\arraybackslash}p{0.2\hsize}|}
    \hline
    \textbf{ } & 
        \textbf{Cards} & 
        \textbf{Activity} & 
        \textbf{Setting} & 
        \textbf{Audience (N)} & 
        \textbf{Duration} & 
        \textbf{Evaluation} \\ \hline
    CS1 & 
        v1 & 
        Reflection & 
        Potsdam, 2022, hybrid & 
        Domain-experts, researchers, designers and students (30) & 
        half day & 
        Group discussion \& Virtual Whiteboard \\ \hline
    CS2 & 
        v1 & 
        Ideation & 
        Mannheim, 2022, in-person & 
        Domain-experts, researchers and students (5) & 
        half day & 
        Group discussion \\ \hline
    CS3 & 
        v2 & 
        Reflection \& Ideation & 
        Taipei, 2023, in-person & 
        Researchers, practitioners and students (26) & 
        full day & 
        Group discussion \& Survey \\ \hline
    CS4 & 
        v2 & 
        Reflection \& Ideation  & 
        Mannheim, 2023, in-person & 
        Domain-experts, researchers and students (12) & 
        half day & 
        Group discussion \& Survey \\ \hline
    \end{tabularx}
    \caption{Overview of the four case studies, their activities, settings, audience, duration, and evaluations.}
    \label{tab:casestudies}
\end{table*}

As highlighted in section \hyperref[sec:genesis]{Genesis}, the case studies were an essential part of the iterative human-centric design process, to gain a more in-depth understanding of the card deck's usage by stakeholders within different workshop settings, to further refine the cards and activities. Therefore, we conducted four case study workshops with different settings (Table \ref{tab:casestudies}).

All workshops followed the same setup. A facilitator explained the card deck and the activities, and guided the participants through the workshop and activities. For the reflection activity, we pre-selected data visualisations, which participants would review and discuss (see Table \ref{tab:procedure}). For the ideation activity, a specific context and requirements from domain experts were provided as a basis to use the card deck (Table \ref{tab:procedure}). 

The two pilot workshops CS1 and CS2 served as both a proof of concept, and to gather initial feedback. CS1 was held during the CityVis Workshop 2022, focusing on the critical analysis of existing urban data visualizations selected from the competition winners of CityVis' competition 2022 (reflection activity). This workshop was conducted in a hybrid format, incorporating both digital and physical iterations of the card deck used by distinct groups. In subsequent workshops, our focus shifted exclusively to the physical version. This decision was informed by feedback from participants, who highlighted the social benefits of the in-person settings. CS2 was part of a smart city research project, dedicated to employing the cards for designing a public-facing data visualization (ideation activity). CS3 was held at a technical university, as a student workshop, working on local urban data visualisation projects, in a round of each reflection activities, followed by ideation activities to develop improvements for the visualisations, combining both activities. CS4 was part of an ideation workshop, between domain-experts, data visualisation researchers and students, within a collaboration project on developing visualisations for an urban revitalization project in Berlin.

Each workshop was concluded with a joint evaluation of the cards and activities through group discussion. In-person workshops involved facilitators note-taking during the group discussions while in the hybrid workshop CS1, we provided virtual whiteboards with a set of prompts to collect feedback from the remote participants. The group discussions were structured to ask questions about positive and negative aspects of the experience, suggestions and possible use cases for the cards. Additionally, we observed in all workshops how participants used the card deck, and what collaborative activities emerged. 

In CS3 and CS4, our aims were to assess the effect of the adaptations, following feedback from the initial round, and to gather more in-depth insights from participants. Therefore, in addition to the group discussions we introduced a questionnaire after these workshops. The questionnaire contained questions from Aarts et al.'s design card sets categorization \cite{aarts2020design} related to the visual design of the cards. As Aarts et al. suggests, the design of the cards affects how likely users are to use them. This includes whether they look modern or dated, are visually attractive or unattractive, and have a clear visual hierarchy. Aarts et al.’s results indicate that users gravitate towards designs that are visually structured and attractive. Additionally, we involved scales used to evaluate design card sets from Mora et al. \cite{mora2017tiles} and Mueller et al. \cite{mueller2014supporting}. This allowed us to design the survey to evaluate multiple dimensions of the cards: 1) Design (Q2, 3, 4, 5, 2) Activity focused use (Q6, 7, 12) 3) General use (Q1, 9, 13) as well as 4) Social aspects (Q10, 11). Each question required participants to rate their level of agreement with a given statement using a 5-point Likert scale (see Fig.~\ref{fig:surveyresults}).

We thematically clustered insights from group discussions, open-ended survey feedback, and facilitator observations using affinity mapping. This process allowed us to identify recurring themes and patterns, which we then used to extract key design directions for refining the cards and activities in the next iteration. 

\subsection{Feedback}

The UDV Cards were found to be versatile, with participants identifying various potential use cases (such as co-creation workshops, or education settings). In the following, we highlight some of the key outcomes that surfaced during discussions across various workshops. The cards were seen as a \emph{valuable learning tool for stakeholders from different backgrounds}, as noted by four participants, enabling them to understand and engage with the process of urban data visualization. Two participants specifically noted their usefulness for \emph{critiquing and evaluating} existing visualizations, while two others envisioned their value in \emph{co-designing} new ones. Three participants emphasized the potential in \emph{comparing the properties and their advantages and disadvantages} of different prototypes, discussing the requirements of new visualizations, and even sparking discussions in broader campaign settings. Four participants appreciated the card deck for \emph{initiating discussions and providing multiple parallel perspectives}. In the hybrid workshop, participants expressed a preference for the physical version of the cards due to their haptic qualities, which seemed to enhance engagement. The quality of the cards was praised, with participants appreciating their board game-like character, which some felt added an element of engagement and playfulness to the process. Additionally, two participants highlighted how the cards effectively provoked focused critique and stimulated rich discussions, reinforcing their role as a structured yet flexible tool for exploration and debate.

The two pilots highlighted the usefulness of the tool in the intended settings while also revealing challenges that were addressed in the subsequent design iteration. The primary issues concerned the complexity of the initial card deck, such as an overabundance of disparate elements and excessive text. To resolve these, the second iteration consolidated the deck into a consistent card design across all elements, minimized text, and enhanced the card usage process within the activities. While the cards were generally well-received, some participants reported \emph{feeling overwhelmed}, particularly at the beginning, due to the large number of dimensions and considerations presented. It was suggested that the toolkit could benefit from an on-boarding tour to help users familiarize themselves with the content more quickly. Some participants also felt that the matching of dimension and consideration cards was unnecessary and added to the complexity of the tool, potentially making it less accessible for non-datavis-experts, which led us to the refining of the processes of the activities.

\begin{figure}[t]
  \centering
  \includegraphics[width=1\linewidth]{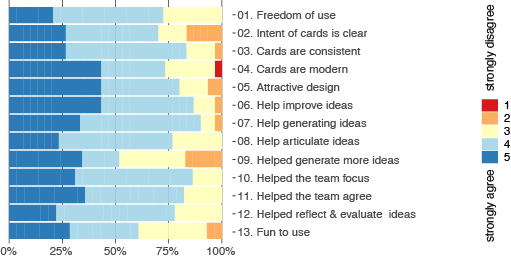}
    \vspace*{-5mm}
  \caption{Survey results from CS3 and CS4 participants responding to a questionnaire based on design cards literature.}
  \label{fig:surveyresults}
\end{figure}

%\subsubsection{Survey Results}

The survey was deployed in the CS3 and CS4 workshop, on the second iteration of the cards, because the workshops focused on both reflection and ideation activities. 24 (CS3) + 6 (CS4) participants filled out the survey at the end of the workshops, before the group discussion. The participants included 4 (2 + 2) researchers/practitioners and 26 students (22 + 4). Across all dimensions the mean and median were all above neutral towards a positive effect (see Fig.~\ref{fig:surveyresults}). Particularly the social effects of helping the team focus (Q10) and agree on discussed items (Q11), were ranked the highest. Within the activities the improvement (Q6) and generation (Q7) of ideas was ranked most positive. The attractiveness of the card's design was also much appreciated by the participants (Q5). Confirming the feedback from the group discussions, the clear intent of cards (Q2) and the freedom of use (Q1) was ranked slightly lower, which led us to the improved final version in the last iteration, with more clear guidelines and instructions.

\begin{figure*}[!t]
  \centering
  \includegraphics[width=\textwidth]{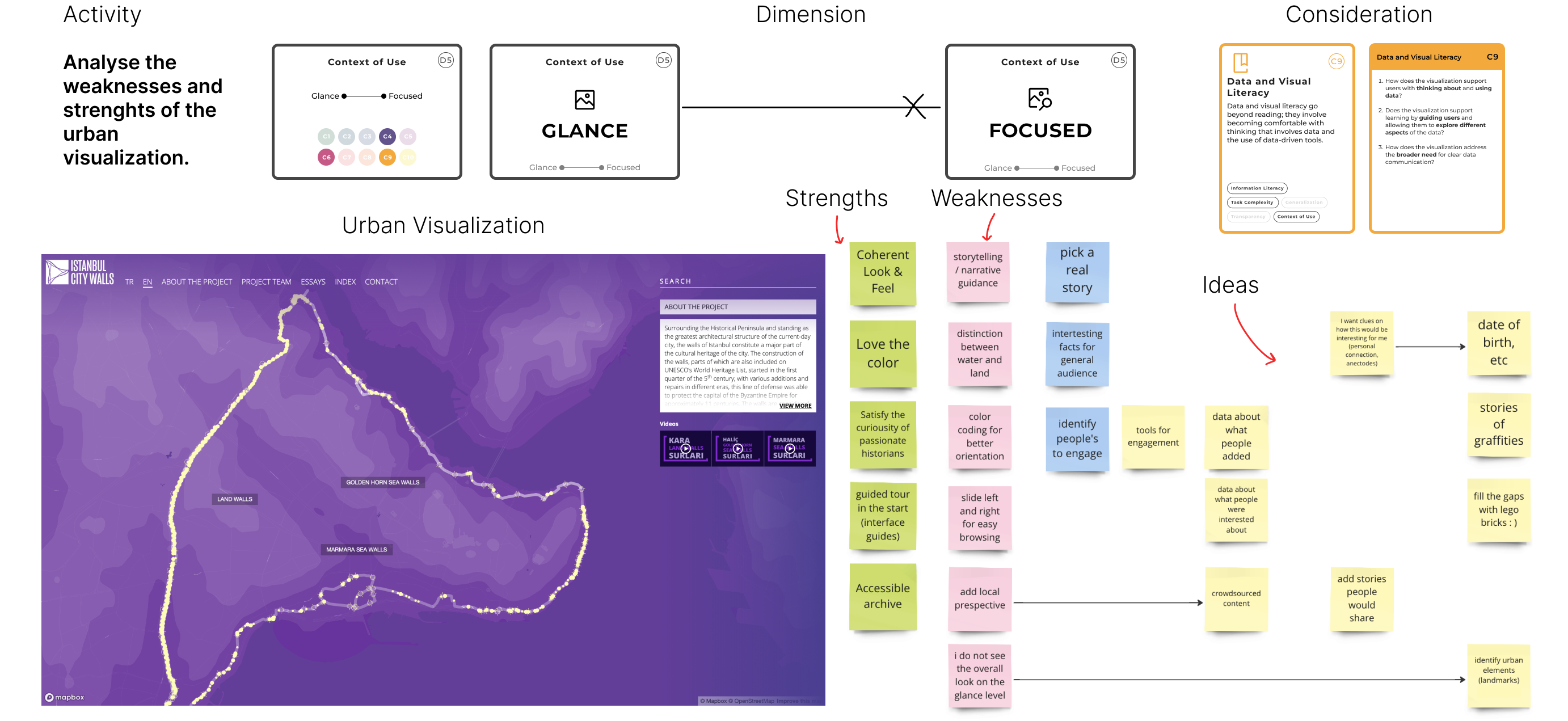}
  \vspace*{-5mm}
  \caption{Workflow for the reflection activity using UDV card deck. The figure shows the stages of the activity, where participants started with exploring an existing urban visualization, selecting related related dimension and consideration. For this case, participants selected context of use dimension and decided that this visualization is used in a focused context. Participants selected Data and Visual Literacy Consideration and discussed the strengths and weaknesses of the visualization based on this consideration. Lastly, they generated ideas to improve based on the discussed points.}
  \label{fig:citywallsworkshop}
\end{figure*}

\subsection{Example Activities with UDV Cards}

To demonstrate the use case, we showcase two real-world activities: One in which the UDV cards helped reflect and discuss an existing urban data visualization, and one where the cards have been used as part of a larger workshop activity to co-design early visualization ideas.

\subsubsection{Reflection Activity for The Istanbul City Walls Project (CS1)} 

The objective of this activity was to engage participants in a structured discussion on an existing urban visualization. The activity began by exploring a visualization focused on Istanbul's historical City Walls for five minutes to understand its general purpose and functions. After exploring the visualization, the groups discussed and selected one dimension along with a related consideration deemed most meaningful for further discussion. The group selected a dimension card -- here: "Context of Use" -- and chose to discuss a more focused use in contrast to a visualization aimed for at-a-glance use. The participants then explored the questions provided on the related "Data and Visual Literacy" consideration card. During a 10-minute group discussion, the participants deliberated on the questions outlined on the card. and identified various aspects, including requirements, good practices, and the missing elements in the visualization.

As strengths of the visualization, the participants appreciated the coherent look and feel, color scheme, and accessibility of the archive, noting its appeal to archaeologists and the helpful guided tour feature. However, they identified several areas for improvement under "What's missing," including the need for clearer storytelling and narrative guidance, better visual differentiation between water and land, improved orientation through color coding, and enhanced browsing experience with slide functionality. Additionally, they suggested incorporating the local perspective by collecting crowd-sourced data. Requirements and ideas centered around integrating real stories and interesting facts. Other suggestions included incorporating urban elements like landmarks and even graffiti on walls. See Fig.~\ref{fig:citywallsworkshop} for the outputs from the workshop.

\subsubsection{Design Activity for a Heat Meter Dashboard (CS4)}

The objective of this project was to develop a visualization system to display heat meter data within the Berlin TXL urban development project as a design study. We aimed the system to allow both stakeholders and the public to gain an overview of energy consumption at the former airport site. The project began with our partner introducing the topic, showcasing the datasets available for analysis, and highlighting the specific research challenges. This set the stage for a collaborative co-design workshop a few weeks later that brought together students, visualization researchers, and stakeholders from our partner to collect requirements and ideate on potential visualizations that could help to analyse heat meter data in the context of urban redevelopment.

Adopting a methodological framework for co-creation workshops, the initial step in the workshop involved collecting relevant questions and tasks associated with heat meter analysis. The participants then proceeded to cluster the questions, prioritizing them based on their relevance and potential impact. 

Workshop attendees -- three experts in urban planning, two researchers in visualizations, and seven students from computer science -- were divided into three groups of four. Each group focused on one or more guiding questions and collaboratively sketched visualization ideas in response. This group-based structure was chosen to foster diverse perspectives, encourage knowledge exchange, and generate a broader range of design concepts.
Participants were provided with an additional card deck consisting of visualization techniques\footnote{\url{https://github.com/fhstp/CHOOSE_the_CHART}} to aid selecting appropriate techniques based on task categories and data types. Next, each group discussed and adapted their visualization ideas with the aid of our UDV cards ensuring to consider critical aspects of urban data visualization. The workshop concluded with each group presenting their visualizations to all participants, fostering an environment of collective feedback and insight. 

\begin{figure*}[!htb]
  \centering
  \includegraphics[width=\textwidth]{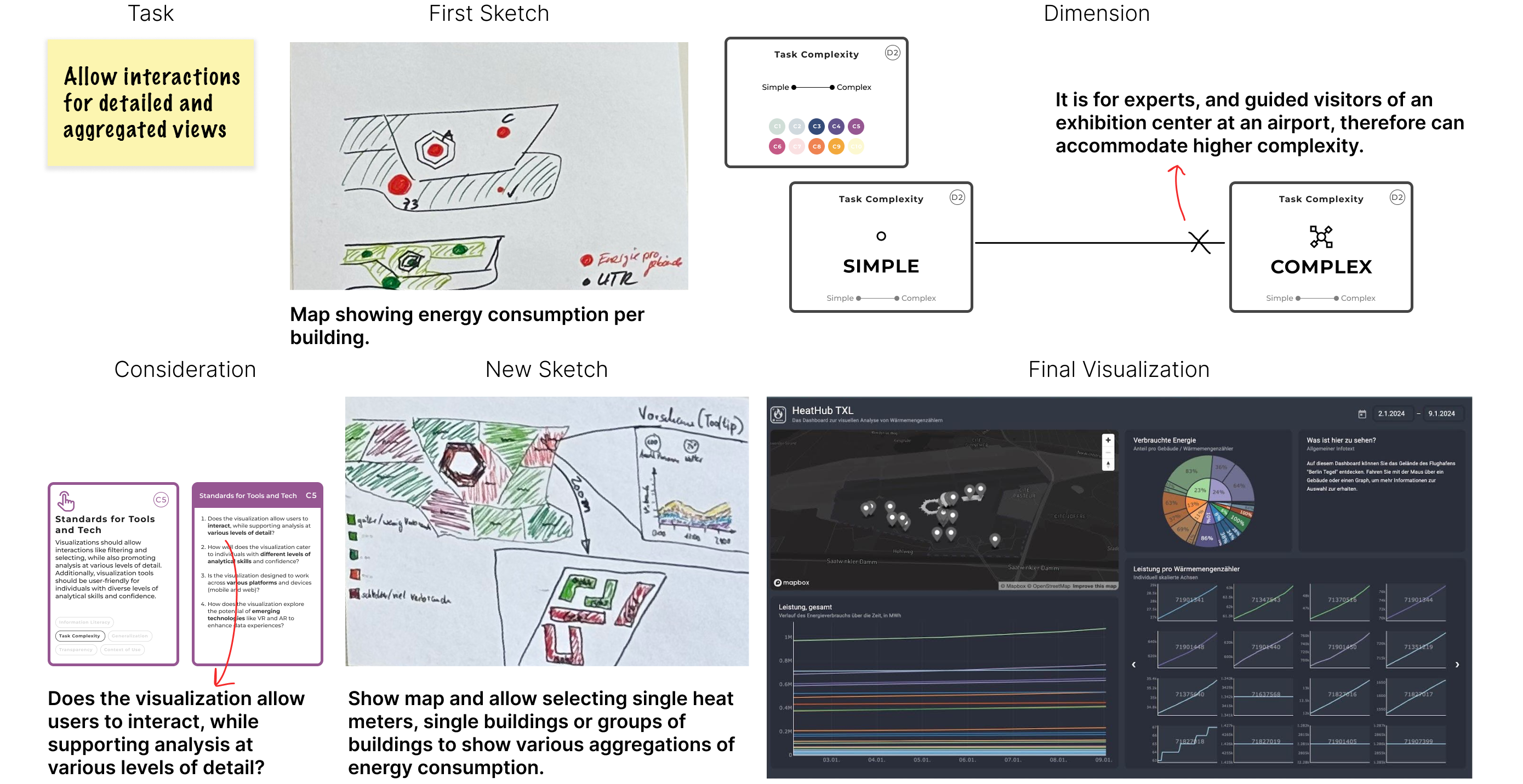}
  \vspace*{-5mm}
  \caption{Workflow from workshop to prototype with the help of the UDV card deck: This figure illustrates the journey from initial workshop activities to the creation of a final prototype, highlighting one specific outcome. Beginning with the selection of a task that garnered significant votes, the group produced an initial visualization sketch. During discussions on task complexity and the integration of a diverse target audience—including experts and visitors at an exhibition center—the consensus was that tasks of higher complexity were preferable, as they facilitated multifaceted perspectives and in-depth exploration. The participants engaged with the 'Standards for Tools and Tech' consideration card, meticulously reviewing the questions before choosing question C5.1 as the focus for refining their sketch within the workshop. The lower right corner of the figure displays the final prototype, featuring a map that enables the selection of individual heat meters, single buildings, or building groups to visualize various aggregations of energy consumption.}
  \label{fig:workshop-to-prototype}
\end{figure*}

In detail, the approach utilizing the UDV cards were as follows:
First, participants took their preliminary sketches addressing a specific question or to facilitate a task identified in the preceding activity. Next, each group was assigned a dimension, pre-selected by the workshop leader in consultation with the stakeholders. Each group engaged in a discussion about this dimension and the visualization's targeted position on the axis. Following this, attendees selected three relevant consideration cards from the deck, carefully examining and reflecting upon the questions presented on the back side of these cards. This process informed their deliberations on the initial visualization design and strategies for its enhancement, aiming to adequately address at least one question from each consideration. Finally, attendees drafted improved visualization sketches on paper, incorporating the insights gained from their discussions. See Fig.~\ref{fig:workshop-to-prototype} for a selection of artifacts from the workshop. Following the workshop, we synthesized the outcomes of the three groups which informed our exploration of the data. In the subsequent weeks, we designed and developed a series of prototypes, resulting in the creation of an interactive heat meter dashboard. This dashboard features of a set of carefully designed visualizations to show spatial, hierarchical and temporal dimensions of the data.

\section{DISCUSSION}\label{sec:discussion}

In this paper, we have presented the iterative development and evaluation of the Urban Data Visualization (UDV) card deck, driven by a diverse group of stakeholders. Throughout our workshops, we observed key instances where the UDV card deck facilitated meaningful discussions and reflections on the complexities and nuances of urban data visualizations. This process has allowed us to discern both the strengths and areas of improvement associated with the use of the UDV cards, which are elaborated below.

\subsection{Limitations}
While the UDV card deck was designed to be adaptable for various user groups, all our case studies were facilitated by an author, potentially influencing participant interactions and leaving open how the deck performs independently. Although this approach offered rich insights for iterative refinement, future studies with external facilitators would help validate the deck’s broader applicability. Additionally, our participant pool, though diverse across urban, visualization, design, and computer science domains, did not include citizens or individuals with minimal visualization experience, limiting our understanding of how the deck might perform in more general public contexts. Lastly, group discussions remained informal, which might have constrained the depth of structured insights we could gather during each session.

\subsection{Refining the Balance: Informing the Design Process while Engaging Participants}

Participants across the workshops appreciated the UDV card deck's functionality, noting its utility in various scenarios ranging from ideation, reflection to education. The tool was particularly recognized as valuable for stakeholders from different backgrounds, enabling a deeper engagement with the process of urban data visualization. Its effectiveness in critically reflecting on and co-designing urban data visualizations was highlighted, along with its capability to foster discussions, guide decision making and provide multiple perspectives on the subject matter. Several suggestions were brought up to enhance the experience of the UDV card deck. A common suggestion was to allow more time and provide more guidance (material) for the initial understanding of the system. The possibility of narrowing down to specific (possibly randomized) dimensions was proposed to make the process less overwhelming. As a solution to this, the introduction of a dice was suggested to add an element of randomness in the selection of cards. The survey conducted during CS3 further reinforced these findings. With 24 participants, including students, researchers and practitioners, we gained a deeper understanding of the card deck’s impact. The survey results indicated a generally positive reception across various aspects of the card deck, particularly in its social effects and the improvement of ideas during activities.

In our case studies, we observed a preference for the physical UDV card deck, in our first case study (CS1). Participants seemed to enjoy the tangible, board game-like nature of the physical cards, which appeared to enhance engagement and enjoyment in the workshop settings. This contrasts with findings from other research, such as Jost et al. \cite{jost2021paper}, which suggest that digital versions of similar tools can be perceived as more supportive, applicable, and enjoyable than their paper counterparts. Our limited data, primarily focusing on the digital version only in CS1, does not allow us to fully explore this contrast. Nevertheless, it does open up avenues for future research into the digital versus physical dichotomy in design tools. Some participants suggested a hybrid approach, starting with physical cards for initial brainstorming and ideation, then transitioning to a digital format for consolidating results, especially in scenarios involving remote or international collaboration. This reflects an interest in flexible tools that adapt to various collaborative environments, suggesting that a combination of physical and digital formats could be an effective way to accommodate diverse user needs. Incorporating additional digital functionalities, such as those proposed by Elsayed et al. \cite{elsayed2023responsible} for guided turn-taking and card rating, could enhance the utility of the UDV card deck in remote or hybrid environments.

We recognized the influence of a participant's experience level on their interaction with the tool, echoing the findings of Yoon et al. \cite{yoon2016developing}. For example, the range of considerations and dimensions felt overwhelming at times, for less experienced participants, therefore, requiring additional guidance and support. This finding aligns with the notion that novice designers may not have the same breadth of strategies as their more experienced counterparts \cite{ahmed2003understanding}. To address this, we found that facilitation becomes increasingly important for those with less experience. Strategies like pre-selection or random selection of cards, as well as limiting the number of dimensions and considerations, proved effective in reducing complexity for these participants (CS4). These approaches helped to make the tool more accessible and manageable, particularly for participants with less experience in design and familiarity with urban data visualization concepts.

We imagine the incorporation of varying setups, such as guided sessions for novices and more open, self-guided formats for experienced users. This adaptability would enable the UDV deck to cater to a broader spectrum of users, from those seeking structured learning pathways to those preferring exploratory, autonomous approaches.

\subsection{Extending Activities: Critique, Create, Calibrate, Curate}

In the workshop CS4, we adapted the card deck activities to enhance visualization ideas generated during the workshop itself. This adaptation does not align precisely with either the ideation or reflection activities originally outlined but rather serves as a hybrid of the two. Drawing from the positive feedback and discussions, we introduce four distinct categories of application for the UDV card deck: \textit{Critique}, where the card deck is employed to systematically analzye and discuss existing urban data visualizations; \textit{Create}, which leverages the card deck for the conceptualization and design of new urban data visualizations; \textit{Calibrate}, using the cards to refine and improve early concepts of urban data visualizations; and \textit{Curate}, which involves using the card deck to systematically collect and organize urban data visualizations. These four Cs -- Critique, Create, Calibrate, and Curate -- represent a novel approach to engaging with urban data visualization. These activities diverge from the categories identified by Aarts et al \cite{aarts2020design}. While the first two activity categories have closer relations (for instance, our \textit{Create} entails their \textit{Brainstorm/Ideate} and \textit{Conceptualization}, or our \textit{Critique} might overlap partly with their \textit{User Validation}), the latter do not. Regarding the relationship to other frameworks, such as the Design Activity Framework for Visualization Design \cite{mckenna2014designactivity}, or the Nested Model \cite{munzner2009nested}, our four Cs offer a more orthogonal perspective. These frameworks typically describe a linear or iterative process through the design phase, emphasizing sequential steps towards the creation and evaluation of a design. In contrast, our four Cs are designed to be more flexible and independent, allowing for activities to be engaged with at any point and from various entry points, thus providing a multifaceted toolset that complements traditional design methodologies. This flexibility ensures that the UDV card deck can support a wide range of activities that address different aspects in the context of urban data visualizations.

\subsection{Bridging Theory and Practice for Critical Visualization Design}

Critical approaches to visualization design have gained increasing attention in recent years, with scholars emphasizing the need to interrogate power dynamics, assumptions, and decision-making processes in data representation. Building upon work by Dörk et al. \cite{dork2013critical} and more recent contributions from scholars like Akbaba et al. \cite{akbaba2024entanglements}, our research extends critical visualization discourse from theoretical frameworks into practical tools for implementation. UDV Card Deck addresses this gap between theory and practice by operationalizing critical principles into tangible discussion prompts and collaborative design tools.

Dörk et al. \cite{dork2013critical}, outlines a critical approach promoting disclosure, plurality, contingency, and empowerment for examining the ethical implications of visualization design. The UDV Card Deck directly addresses the principle of disclosure by transforming the traditionally opaque process of visualization design decisions into a collaborative and transparent process. By providing a framework for stakeholders to collectively examine, criticize, and prioritize design choices, the card deck aims that decisions are not only disclosed but also justified and deliberated upon by multiple perspectives, which meets the principle of plurality as well. Additionally, the deck operationalizes plurality principle through specific cards such as "Inclusivity and Diversity" and "Citizen Trust". These cards directly prompt stakeholders to consider multiple perspectives and interpretations in visualization design, by asking questions such as "What data does this visualization include and leave out?" and "How does the visualization include crucial perspectives?", the deck encourages designers to move beyond singular readings of urban data. 

Our work addresses several critical points raised by Akbaba et al. \cite{akbaba2024entanglements} regarding data and ethics in visualization research. Akbaba et al. propose viewing data as dynamic knowledge artifacts shaped by sociotechnical systems. UDV card deck guides participants to recognize this fluid nature of data by prompting stakeholders to consider the context and limitations. For instance, the "Data Quality and Quantity" card asks whether the visualization considers how and why data is gathered, or the "Physical Context and Infrastructure" card encourages reflection on how data collection circumstances in the physical world are represented in visualizations. Our approach to ethics resonates with Akbaba et al.'s call for a shift from individual to collective responsibility, as we provide a practical tool for urban stakeholders to collectively discuss critical and ethical concerns related to urban data visualization, creating opportunities for shared reflection and negotiation of practices.

Overall, the UDV Card Deck is a practical tool for translating critical perspectives into actionable design practices. Our approach aligns with Lupi’s concept of data humanism\footnote{\url{http://giorgialupi.com/data-humanism-my-manifesto-for-a-new-data-wold}}, which advocates for more empathetic, human-centered engagements with data, as well as D’Ignazio and Klein’s principles of data feminism \cite{dignazio2023data}, which challenge traditional power dynamics in data collection and visualization. While the card deck is not all-encompassing, it serves as a distilled reflection of insights, offering a framework for urban stakeholders to critically engage with data. These are not closed questions, but rather open discussions that resist singular, definitive answers. By encouraging diverse perspectives and critical reflections, the UDV Card Deck helps co-create more inclusive, ethical, and context-aware visualizations, and fosters a more democratic use of data in urban contexts.

\section{ONGOING AND FUTURE WORK}

The positive reception of the Urban Data Visualization card deck from workshop participants presents promising directions for future research. One significant area is community engagement and growth. Efforts to foster this community includes providing diverse formats of the card deck, such as digital versions and physical copies, along with accessible online resources like a dedicated website and repository. These platforms will not only make the UDV card deck more accessible but will also encourage the exchange of ideas and experiences among users, enhancing the tool's utility and adaptability.

Another key aspect for future exploration is the adaptation of the UDV card deck to different levels of user expertise. Recognizing the varied approaches of novice and experienced users. Future iterations of the card deck will aim to offer a spectrum of engagement levels, from guided sessions with facilitators for beginners to more autonomous, self-guided explorations for advanced users. We also plan to investigate more systematic methods for card familiarization and collaboratively prioritizing dimensions, ensuring that participants can navigate and customize the deck’s wide range of considerations to their specific project goals. This approach will ensure that the card deck remains an effective and versatile tool for a broad range of users, from those in educational settings to professionals in the field. Additionally, expanding the card deck's applications to include individual reflection and ideation exercises, which could open new avenues for its use beyond group workshops, providing valuable insights into its effectiveness in different contexts.

As highlighted above, all case studies were led by one of the authors as a facilitator. Moving forward, we plan to gather feedback from a broader range of users who employ the UDV cards in their own environments. This will help us to better assess the deck's effectiveness and versatility across different user experiences and further tailor it to meet the diverse needs of its users. Through these focused efforts, we aim to continually refine the UDV card deck, ensuring its relevance and efficacy in facilitating understanding and collaboration in the field of urban data visualization. We are calling on researchers and designers to adapt and extend activities supported by the UDV card deck, and to share theirs with the community. Our 4 Cs (Critique, Create, Calibrate, Curate) act as a scaffolding to collect activities in a structured manner. We share these activities in the current card deck and in the UDV Repository.

\section{CONCLUSION}

The Urban Data Visualization card deck offers a tangible, and engaging way to facilitate urban data visualization design. Reflecting on four case studies and the feedback received, we found the UDV cards to be a versatile tool, useful in multiple scenarios ranging from critically reflecting on existing visualizations to co-designing new ones. While designing visualizations for real-world problems is context-dependent and inherently subjective \cite{meyer_criteria_2019}, the UDV cards serve as a bridge between theory and practice, making the requirements and considerations of urban data visualizations accessible to a wider range of stakeholders. Through the case studies, the feedback gathered from participants, and our iterative approach, we are confident that the card deck can aid designers, researchers, and educators in creating carefully considered urban data visualizations. Future efforts will focus on expanding the card deck's reach, adapting it for various expertise levels, and building a community around it. The UDV card deck's journey is an ongoing process, and we aim to continuously refine it based on user feedback, ensuring its effectiveness and relevance in urban data visualization.

\section{ACKNOWLEDGMENTS}
 We are thankful to all the people who took the time to take part in the workshops, and to the reviewers for their helpful feedback.

\def\refname{REFERENCES}

\bibliographystyle{IEEEtran}
\bibliography{UDVCardDeck-CGA}

\begin{IEEEbiography}{Damla Çay}{\,} is a researcher at Moholy-Nagy University of Art and Design. Her research interests include human-data interaction and participatory design. Contact her at damlacay@gmail.com
\end{IEEEbiography}

\begin{IEEEbiography}{Till Nagel} is a research professor for visual analytics at Technische Hochschule Mannheim, where he leads the Human Data Interaction Lab. Contact him at t.nagel@hs-mannheim.de.
\end{IEEEbiography}

\begin{IEEEbiography}{Sebastian Meier} is a professor for knowledge transfer design, at Potsdam University of Applied Sciences. With his colleagues he runs the Interaction Design Lab. Contact him at sebastian.meier@fh-potsdam.de
% , investigating design at the intersection of AI, InfoVis, GeoVis, HCI and participation.
\end{IEEEbiography}

\end{document}